\documentclass[10pt,conference,compsoc]{IEEEtran}
\IEEEoverridecommandlockouts
\usepackage[T1]{fontenc}
\usepackage{cite}
\usepackage{amsmath,amssymb}
\usepackage{graphicx}
\usepackage{booktabs}
\usepackage{array}
\usepackage{multirow}
\usepackage{xcolor}
\usepackage{tikz}
\usetikzlibrary{positioning,arrows.meta}
\usepackage{pgfplots}
\pgfplotsset{compat=1.17}
\usepgfplotslibrary{groupplots}
\usepackage[hidelinks]{hyperref}
\usepackage{flushend}

\newcommand{\pred}[1]{\textsf{#1}}
\AtBeginDocument{}
\begin{document}
\title{Temporal Rules and Model Explanations for Threat Hunting: A Comparative Study}
\author{
\IEEEauthorblockN{Nikolaos Kekatos\IEEEauthorrefmark{1},
Priyanka Sinha\IEEEauthorrefmark{2},
Antonio Anastasio Bruto da Costa\IEEEauthorrefmark{3},\\
Alexios Lekidis\IEEEauthorrefmark{4},
Pabitra Mitra\IEEEauthorrefmark{5},
Marina Korgiala-Karyda\IEEEauthorrefmark{4} and
Mihaela Curca\IEEEauthorrefmark{6}}
\IEEEauthorblockA{\IEEEauthorrefmark{1}Clone Systems, Larnaca, Cyprus, nkekatos@clone-systems.com\quad
\IEEEauthorrefmark{2}Docyt, Pune, India, priyanka.sinha.iitg@gmail.com}
\IEEEauthorblockA{\IEEEauthorrefmark{3}Pure Silicon Solutions, Birmingham, United Kingdom, antonio.cse.iitkgp@gmail.com}
\IEEEauthorblockA{\IEEEauthorrefmark{5}Indian Institute of Technology Kharagpur, India, pabitra@gmail.com}
\IEEEauthorblockA{\IEEEauthorrefmark{4}University of Thessaly, Larissa, Greece, alekidis@uth.gr, korgialamarina@gmail.com}
\IEEEauthorblockA{\IEEEauthorrefmark{6}Romanian National Cyber Security Directorate (DNSC), Bucharest, Romania, mihaela.curca@dnsc.ro}
}
\maketitle
{\renewcommand{\thefootnote}{}\footnotetext{\copyright~2026 IEEE. Personal use of this material is permitted. Permission from IEEE must be obtained for all other uses, in any current or future media, including reprinting/republishing this material for advertising or promotional purposes, creating new collective works, for resale or redistribution to servers or lists, or reuse of any copyrighted component of this work in other works. This work has been accepted for publication in the workshop proceedings of the 2026 IEEE International Conference on Big Data (BigData 2026), 9th Annual Workshop on Cyber Threat Intelligence and Hunting (CyberHunt 2026).}}

\begin{abstract}
A threat hunt starts from a hypothesis that an analyst can read, run and refute. In this paper, we study whether rules learned from labelled network traffic can serve as such hypotheses. We compare a temporal rule miner (PSI-Miner), a rule-list learner (RIPPER), a shallow decision tree, gradient boosting explained by SHAP, Anchors, and an exhaustive search over two-step rules. Each rule is compiled to SQL and scored as a hunt query on hosts not used for training. On synthetic traffic in which only the order of two events separates attacking from benign hosts, every method that sees event order recovers it, and no method on per-host summaries does. A host-level score can still hide missed events. When the delay between the two events varies, the mined rule finds almost every attacking host but misses every attack instance with a long delay. On a labelled backbone trace from the MAWI archive, gradient boosting on per-host summaries gives the best model, and a shallow tree on the same summaries gives the best executable query. Most labelled hosts are servers that answer flagged clients, and the temporal rules there capture how close two events are in time and ignore their order. The mined rules are short enough to read in full and run over a backbone-sized table in seconds.
\end{abstract}

\section{Introduction}
\label{sec:introduction}

\noindent Threat hunting searches for adversary activity that automated detection has missed~\cite{mahboubi2024hunting}. A hunt is driven by a hypothesis, such as ``a host that sends SYN packets and then contacts many ports is scanning''. The analyst turns the hypothesis into a query, runs it over telemetry and inspects the hosts it returns. A useful hypothesis is readable, so that the analyst can judge it before running it, and checkable, so that its hits can be confirmed or rejected on new traffic.

Machine learning can propose such hypotheses in several ways. Temporal rule miners such as PSI-Miner~\cite{brutodacosta2021psiminer} learn formulas that state which conditions are followed by a target event within a time window. Rule learners such as RIPPER (Repeated Incremental Pruning to Produce Error Reduction)~\cite{cohen1995ripper} and shallow decision trees learn conjunctions over features. Post-hoc methods explain an opaque model, either globally by feature attributions such as SHAP (SHapley Additive exPlanations)~\cite{lundberg2017shap} or locally by rules such as Anchors~\cite{ribeiro2018anchors}. Each output can be turned into a query, but the methods differ in what the query can express. A rule over per-host aggregates cannot express that one event precedes another, a rule over lagged features can express it only up to a fixed lag, and a temporal miner learns the delay as part of the rule.

Many attacks are defined by such an order. A scan probes before it connects, and a brute-force attempt fails before it succeeds. A query that encodes this order describes the attack more closely than a query that only correlates with it. Earlier work by Sinha et al.\ applied PSI-Miner to IPv6 captures and proposed permutation controls that test whether a mined rule depends on event order~\cite{sinha2026csr}. That study found that the dominant rule described a co-occurrence inside single packets. It did not compare the miner with other explanation methods.

In this paper, we compare these method families as sources of hunt queries. All methods use the same hosts and the same Boolean conditions on traffic features, which we call predicates. The methods learn from different views of the data. Some learn whether a given second contains anomalous traffic, from that second and the seconds before it. Others learn whether a host is anomalous, from summaries of all its traffic, and these summaries also include means and maxima of the underlying counts. Each compared entry is therefore a complete configuration of method, data view and learning target. A difference between two entries does not isolate the effect of the algorithm or of the view, and we separate the view from the feature representation in one additional experiment.

We first compare the methods on a synthetic control, in which anomalous and benign hosts differ only in the order of two events. We then add stray events and a variable delay between the two events. Finally, we evaluate the methods on a labelled backbone trace from the MAWI (Measurement and Analysis on the WIDE Internet) archive, with the MAWILab labels for the same day~\cite{fontugne2010mawilab}. In every case, the unit of comparison is the hunt query. A rule-form output is executed without the model that produced it, and we compile it to SQL over a table with one row per host and second. For each query we report its size, how well it finds the anomalous hosts among hosts not used for training, its score on traces with the event order destroyed, and its run time. We ask three research questions.

\begin{itemize}
\item \textit{RQ1.} When anomalous and benign hosts differ only in the order of two events, which explanation methods produce a hunt query that recovers this order?
\item \textit{RQ2.} How does recovery change with stray events and with a variable delay between the two events?
\item \textit{RQ3.} On labelled backbone traffic, how do the methods compare as hunt queries, and which of them gain from event order?
\end{itemize}

The contributions of this paper are the following.
\begin{enumerate}
\item An evaluation protocol for learned hunt queries that scores a fitted model and an executable query separately, and measures planted-order recovery, episode coverage, order sensitivity, size and run time (Section~\ref{sec:protocol}).
\item A controlled comparison showing that host-level scores hide missed events. A four-literal mined rule keeps a host-level F1 score (the harmonic mean of precision and recall) of 0.993 but misses every episode with a delay above six seconds, and lagged rules with a three-second budget match almost every episode only by also matching about two thirds of the benign ones. The temporal miner tolerates delay variability up to the bound of its sequence length, and the lag-based learners and the two-step rules tolerate stray events (Sections~\ref{sec:rq1} and~\ref{sec:rq2}).
\item A real-data study on a MAWI trace over five splits. Most labelled hosts are responders, PSI-Miner's rules stay below the score of flagging every host, and the best two-step rule is insensitive to event order (Section~\ref{sec:rq3}).
\end{enumerate}
The code, the mined rules and the host lists are available at \url{https://github.com/nikos-kekatos/threat-hunting-temporal-rules}.

\section{Background and Related Work}
\label{sec:background}

\noindent\textit{Threat hunting.} Mahboubi et al.\ review hunting techniques and describe the hypothesis-driven hunt as the central loop of the practice~\cite{mahboubi2024hunting}. Machine learning enters this loop mostly as a source of leads. Arag\'ones Lozano et al.\ build a hunting architecture for critical infrastructures around learned detectors~\cite{aragones2023hunting}. Threat-intelligence pipelines that grade indicators by confidence before enforcement supply hunts with candidate indicators~\cite{kekatos2026cti}. In such designs the analyst receives a score or an indicator and still has to formulate the hypothesis. The methods compared here produce the hypothesis.

\textit{Explainable intrusion detection.} Neupane et al.\ survey explainable intrusion detection and separate post-hoc explanations of opaque models from models that are interpretable by construction~\cite{neupane2022xids}. LIME (Local Interpretable Model-agnostic Explanations) fits a local linear surrogate around an input~\cite{ribeiro2016lime}. Anchors returns an if-then rule that holds with high precision near one input~\cite{ribeiro2018anchors}. SHAP assigns each feature an additive contribution to one prediction, and the mean absolute contribution ranks features globally~\cite{lundberg2017shap}. Rudin argues for interpretable models in high-stakes decisions~\cite{rudin2019stop}, and Sommer and Paxson point out that a false alarm in network security is costly to investigate~\cite{sommer2010closed}. Unsupervised detectors such as Kitsune score packets by reconstruction error~\cite{mirsky2018kitsune}, which gives the analyst a score and no stated condition.

\textit{Rule learning.} RIPPER learns an ordered list of conjunctive rules for the positive class by growing and pruning one rule at a time~\cite{cohen1995ripper}. A depth-limited decision tree is a readable rule set of the same kind. Neither represents time. Lagged copies of the features give both a fixed temporal horizon. Gradient boosting (GBM)~\cite{friedman2001gbm} is the opaque model explained by SHAP and Anchors in this study.

\textit{Temporal rules for network security.} Bro, now Zeek, expresses detection logic as scripts over connection events~\cite{paxson1999bro}. Temporal logic has been used to write misuse signatures for network intrusion detection~\cite{ahmed2011temporal}, and sequential hypothesis testing detects port scans from the order of connection outcomes~\cite{jung2004trw}. Runtime monitors check temporal security properties over the event streams of edge-IoT systems~\cite{kekatos2026edgeiot,kekatos2026hybridrv,kekatos2026fabric} and over the actions of tool-using language-model agents~\cite{kekatos2026agentrv}. These properties are written by hand.

\textit{Sequence and episode mining.} Frequent episode mining finds partially ordered event patterns that occur within a time window~\cite{mannila1997episodes}, and sequential pattern mining such as PrefixSpan finds frequent subsequences in sequence databases~\cite{pei2001prefixspan}. Both count frequency and do not learn a rule for a target class. DeepLog learns normal log-key sequences with a recurrent network and flags deviations~\cite{du2017deeplog}. Recurrent, attention-based and graph-based sequence models of this kind output a score for an input and state no condition that an analyst could run as a query. We therefore do not include them as query sources. As an opaque reference we use gradient boosting on lagged features, which can combine any order relation within its lag budget. Decision trees over signal temporal logic learn classifiers whose nodes are temporal formulas~\cite{bombara2016stltree}. Of these families, they are the closest to the temporal miner studied here.

\textit{Specification mining.} Texada mines linear temporal logic properties from software logs~\cite{lemieux2015texada}, and Bartocci et al.\ survey the mining of signal temporal logic formulas~\cite{bartocci2022stlmining}. PSI-Miner learns rules over Boolean predicates on time series~\cite{brutodacosta2021psiminer}. A rule has the form $\alpha \Rightarrow \Diamond_{[a,b]}\,\tau$ and reads ``whenever the sequence $\alpha$ is observed, the target $\tau$ holds at some time between $a$ and $b$ seconds after the end of $\alpha$''. The antecedent $\alpha$ is a sequence of conjunctions of predicates. We write $c_0 \,\#\#[l{:}h]\, c_1$ for ``$c_0$ holds, and $c_1$ holds between $l$ and $h$ seconds later''. Sinha et al.\ showed that such a rule can be accepted as temporal although its window does no work~\cite{sinha2026csr}.

\textit{Datasets and labels.} Most learned intrusion detectors are trained on laboratory datasets such as CICIDS2017~\cite{sharafaldin2018cicids}, in which Engelen et al.\ found labelling errors that change reported accuracy~\cite{engelen2021cicids}. MAWILab labels real backbone traffic by combining four unsupervised detectors with a graph-based method that accepts an anomaly when several detectors agree~\cite{fontugne2010mawilab}. The labels are produced without manual confirmation, and the traffic is real backbone traffic.

\section{Methods, Data and Evaluation}
\label{sec:methods}

\noindent All methods use the same per-second traces and the same predicate vocabulary (Table~\ref{tab:preds}). A trace has one row per host and second. Each predicate is a fixed threshold on one feature of that second, chosen from the meaning of the feature before any data were inspected. The target \pred{ANOM} holds in a second with at least one anomalous packet.

\begin{table}[t]
\centering
\caption{Predicate vocabulary over one-second bins. Small packets have at most 60 bytes. \pred{ANOM} is the target.}
\label{tab:preds}
\scriptsize
\setlength{\tabcolsep}{3pt}
\begin{tabular}{@{}ll@{\hspace{6pt}}ll@{}}
\toprule
\textbf{Predicate} & \textbf{Condition} & \textbf{Predicate} & \textbf{Condition}\\
\midrule
\pred{ACTIVE} & packets $\ge 1$ & \pred{SYN\_DOM} & SYN share $\ge 50\%$\\
\pred{PKTS\_HI} & packets $\ge 20$ & \pred{SYNACK} & SYN-ACK $\ge 1$\\
\pred{DST\_MANY} & dest.\ addresses $\ge 10$ & \pred{RST} & RST $\ge 1$\\
\pred{DST\_VMANY} & dest.\ addresses $\ge 100$ & \pred{UDP\_DOM} & UDP share $\ge 50\%$\\
\pred{DPORT\_MANY} & dest.\ ports $\ge 10$ & \pred{ICMP} & ICMP $\ge 1$\\
\pred{DPORT\_VMANY} & dest.\ ports $\ge 100$ & \pred{SMALL\_DOM} & small share $\ge 80\%$\\
\pred{BPP\_LARGE} & bytes/packet $\ge 1000$ & \pred{ANOM} & anom.\ packets $\ge 1$\\
\bottomrule
\end{tabular}
\end{table}

\begin{figure*}[t]
\centering
\begin{tikzpicture}[font=\footnotesize, >={Stealth[length=1.6mm]}, x=2.0mm, y=1.15mm,
  box/.style={draw, rounded corners=1pt, align=center, inner sep=1.2pt},
  src/.style={box, fill=gray!8, text width=22mm, minimum height=39mm},
  view/.style={box, fill=gray!20, text width=24mm, minimum height=10mm},
  meth/.style={box, text width=36mm, minimum height=4.4mm},
  query/.style={box, fill=black, text=white, font=\footnotesize\bfseries, text width=18mm, minimum height=4.4mm},
  model/.style={box, dashed, text width=18mm, minimum height=4.4mm},
  lab/.style={font=\footnotesize\itshape, text=black!70}]
\node[lab] at (5.5,18.5) {data};
\node[lab] at (23,18.5) {view};
\node[lab] at (46.5,18.5) {method};
\node[lab] at (66.5,18.5) {output};
\node[lab] at (81,18.5) {scored by};
\node[src] (tr) at (5.5,-1) {per-second traces\\of training and\\held-out hosts,\\predicates of\\Table~1};
\node[view] (tv) at (23,11) {temporal\\(order)};
\node[view] (bv) at (23,-1) {bin\\(lags $0..L$)};
\node[view] (hv) at (23,-13.25) {host\\(aggregates)};
\foreach \v in {tv,bv,hv} \draw[->] (tr.east) -- (\v.west);
\node[meth] (m1) at (46.5,13.25) {PSI-Miner};
\node[meth] (m2) at (46.5,8.75) {pair rules};
\node[meth] (m3) at (46.5,3.5) {tree, RIPPER};
\node[meth] (m7) at (46.5,-1) {Anchors on GBM};
\node[meth] (m4) at (46.5,-5.5) {GBM (+ SHAP)};
\node[meth] (m5) at (46.5,-11) {tree, RIPPER};
\node[meth] (m6) at (46.5,-15.5) {GBM (+ SHAP)};
\foreach \m/\v in {m1/tv,m2/tv,m3/bv,m7/bv,m4/bv,m5/hv,m6/hv} \draw[->] (\v.east) -- (\m.west);
\foreach \m/\o in {m1/q1,m2/q2,m3/q3,m7/q7,m5/q5} {\node[query] (\o) at (66.5,0 |- \m) {query}; \draw[->] (\m) -- (\o);}
\foreach \m/\o in {m4/d4,m6/d6} {\node[model] (\o) at (66.5,0 |- \m) {model}; \draw[->] (\m) -- (\o);}
\node[box, text width=24mm, minimum height=39mm, fill=gray!8] (sc) at (81,-1) {host F1,\\episodes matched,\\planted-order\\recovery,\\F1 on permuted\\traces,\\size, SQL time};
\foreach \o in {q1,q2,q3,q7,q5,d4,d6} \draw[->] (\o.east) -- (sc.west |- \o);
\end{tikzpicture}
\caption{Data views, methods and outputs. Executable queries and fitted models are scored apart on the same held-out hosts, by host F1, episodes matched and event precision, planted-order recovery, F1 on order-permuted traces and size. Rule outputs are also compiled to SQL and timed.}
\label{fig:workflow}
\end{figure*}
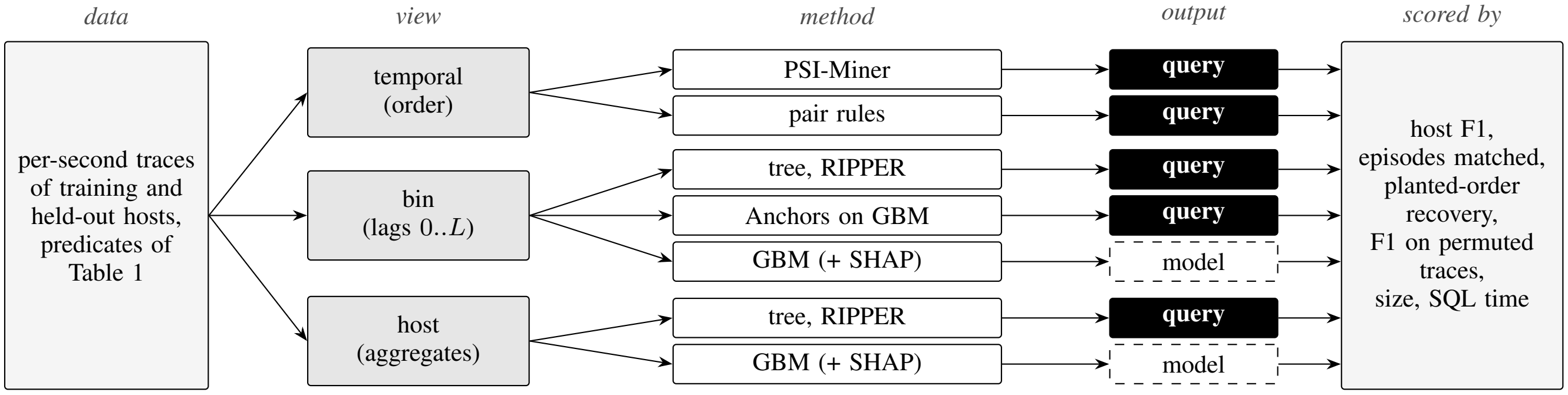

The methods differ in the view of the data they learn from (Table~\ref{tab:methods} and Fig.~\ref{fig:workflow}). All of them are trained on the same hosts and scored on the same held-out hosts, on a synthetic control and on a labelled backbone trace.

\subsection{Methods compared}
\label{sec:methodlist}

\textit{Temporal view.} PSI-Miner reads the training traces directly and learns rules with explicit delays. It runs with sequence length 4, delay resolution one second, tree depth 4 and the given predicates only. Its explanation bias selects whether it explains the target or its negation~\cite{brutodacosta2021psiminer}. We report bias 0, which explains both, and bias $+1$, which explains the target. Predicates that are constant over the training traces are removed before mining. Two of its rules are scored as queries, the one with the highest train-side correlation reported by the miner and the one with the highest host F1 on the training hosts. The union of all its target rules is scored as its playbook.

\textit{Exhaustive pair rules.} A second temporal learner enumerates every rule $A \,\#\#[lo{:}hi]\, B$ with two different predicates of Table~\ref{tab:preds} other than \pred{ACTIVE} and \pred{ANOM} and $1 \le lo \le hi \le 8$. A host matches when it has a second with $A$ and a second with $B$ between $lo$ and $hi$ seconds later. The 4,752 candidates are scored by host F1 on the training hosts, and the best one (ties broken by the narrower window) is frozen. The bound of eight seconds corresponds to the lag budget $L=8$.

\textit{Bin view.} Each second becomes one example whose features are the predicates at lags $0,\dots,L$, where $P\_\mathrm{lag}k$ is the value of $P$ held $k$ seconds earlier. The label is \pred{ANOM} in that second. A depth-3 decision tree, RIPPER and gradient boosting are trained on these examples. A host is returned by the query when the model is positive in at least one of its seconds, as for a mined rule. The lag budget $L$ is a parameter that the analyst must choose. We use $L=3$ throughout and also $L=8$ in the delay sweep.

\textit{Host view.} Each host becomes one example whose features are the number of active seconds and the maximum and mean of each feature over its active seconds. The label is the host class. A depth-3 tree, RIPPER and gradient boosting are trained on these examples. This view has no notion of order.

\textit{Post-hoc explanations.} For each gradient-boosting model, SHAP ranks the features by mean absolute contribution on training examples~\cite{lundberg2017shap}, and the explanation is the top three features. SHAP gives no query of its own. The boosting model is scored as a model, and the ranking is checked only for the presence of the planted features. On the bin view, Anchors~\cite{ribeiro2018anchors} explains the first positive second of each of up to 20 anomalous training hosts, with precision threshold 0.95. The anchor that occurs most often becomes a conjunctive query. No held-out host is used to generate or select an anchor.

\textit{Analyst playbook.} As a reference without learning, six hypotheses were written before the data were inspected, in the same vocabulary, as same-second conjunctions: H1 network scan (\pred{DST\_MANY} $\wedge$ \pred{SYN\_DOM}), H2 port scan (\pred{DPORT\_MANY} $\wedge$ \pred{SYN\_DOM}), H3 SYN flood (\pred{PKTS\_HI} $\wedge$ \pred{SYN\_DOM} $\wedge$ \pred{SMALL\_DOM}), H4 ICMP sweep (\pred{ICMP} $\wedge$ \pred{DST\_MANY}), H5 UDP scan (\pred{UDP\_DOM} $\wedge$ \pred{DPORT\_MANY}) and H6 rejected connections (\pred{RST} $\wedge$ \pred{PKTS\_HI}). Their union is scored as the analyst playbook on the MAWI hosts.

\begin{table}[t]
\centering
\caption{Methods compared, the view they learn from, and the form of the hunt query.}
\label{tab:methods}
\footnotesize
\setlength{\tabcolsep}{3pt}
\begin{tabular}{@{}lll@{}}
\toprule
\textbf{Method} & \textbf{View} & \textbf{Hunt query}\\
\midrule
PSI-Miner & temporal & sequence with learned delays\\
Pair rules (exhaustive) & temporal & two-step sequence\\
Decision tree, depth 3 & bin, host & positive leaves\\
RIPPER & bin, host & ordered rule list\\
Gradient boosting (SHAP) & bin, host & none (model); SHAP top 3\\
Anchors on boosting & bin & modal anchor (conjunction)\\
\bottomrule
\end{tabular}
\end{table}

\subsection{Data}
\label{sec:data}
\label{sec:synth}

\noindent\textit{Synthetic control.} The control is a diagnostic in which the correct answer is known. It has 300 anomalous and 300 benign hosts with 60-second traces of low background traffic (2 to 6 packets per second). Each host carries three episodes. An episode consists of two one-second bins with the same packet and byte counts (12 packets of 60 bytes), which we call the A second and the B second. In the A second all packets are SYN packets, so \pred{SYN\_DOM} holds, as in the probing step of a scan. In the B second the packets go to 20 destination ports, so \pred{DPORT\_MANY} holds. An anomalous host has A at second $t$ and B at second $t+g$, and \pred{ANOM} holds in the B second. A benign host has the same two seconds in the reverse order and no \pred{ANOM}. Per-host aggregates have the same distribution in both classes, so any query that separates them must use order. A balanced control makes the score of the trivial query that flags every host easy to read, and it keeps enough anomalous hosts to estimate recall on held-out hosts. It does not model the prevalence of attackers on a real network, which we address on the MAWI trace (Section~\ref{sec:rq3}). The base configuration has $g=2$. The noise sweep adds stray A and B seconds to every host at rate $n \in \{0, 0.01, 0.02, 0.05, 0.1\}$. The delay sweep draws $g$ uniformly from $[1,G]$ with $G \in \{2,4,6,8\}$. Episode starts are $2G+3$ seconds apart in the delay sweep and five seconds apart otherwise, so in a benign host an A second is followed by the B second of the next episode only after more than the planted delay. Every configuration is generated with three seeds, and all seeds share one split of the host names. A one-episode control repeats the delay sweep with a single A-B episode per host.

\textit{MAWI backbone trace.}\label{sec:mawi} The MAWI archive publishes a daily 15-minute trace of a transit link of the WIDE backbone, with payloads removed and addresses anonymised. We use the trace of 19 November 2024 (14:00), the most recent day for which MAWILab v1.1 labels are published.
The trace contains 329,975,930 packets from 5,965,233 source addresses over 900 seconds.
A packet is anomalous when it matches a MAWILab rule labelled anomalous, with empty fields acting as wildcards. Two anomalous rules that name only port 443 are dropped, because they would label every HTTPS host. A source address is an anomalous host when it sent at least 50 packets and at least 20\% of them are anomalous. A source is a benign candidate when it sent at least 50 packets and none of them matches any MAWILab rule, including notice rules. Three benign hosts are drawn per anomalous host from the same power-of-two packet-count bin, so that volume alone does not separate the classes. Each selected host gets one row per second with the features of Table~\ref{tab:preds}. The training and held-out split (Section~\ref{sec:protocol}) is repeated with five hash salts. A second labelled day (23 June 2024) tests portability without retraining. MAWILab assigns each anomaly a taxonomy class, such as point-to-point or point-to-multipoint traffic, and a heuristic category. The labels name no attack stage and give no order of steps. The MAWI study measures whether the queries reproduce the host labels and whether they depend on event order, and order recovery is measured on the synthetic control.

\subsection{Evaluation protocol}
\label{sec:protocol}

\noindent\textit{Hunt-query scoring.} Hosts are split into training and held-out halves by a hash of the host name. At most 150 training hosts per class are used, every method is trained on the same ones, and all methods are scored on the same held-out hosts. In the synthetic control this gives 289 training hosts (150 anomalous) and 307 held-out hosts (146 anomalous). On MAWI it gives 300 training hosts (150 per class) and 13,712 to 13,974 held-out hosts per split. Precision is the share of returned hosts that are anomalous, recall is the share of anomalous held-out hosts that are returned, and F1 is their harmonic mean. Where we report a proportion as a count, such as recall over pooled seeds or the share of matched episodes, we give a Wilson score 95\% confidence interval~\cite{wilson1927probable}. This interval for a binomial proportion stays inside $[0,1]$ and remains informative when the count is 0 or equal to the total. On MAWI each host F1 carries a 95\% percentile bootstrap interval over the held-out hosts (2,000 multinomial resamples of the confusion counts). The intervals are computed per method, so a disjoint pair is a conservative indication of a difference between two methods scored on the same hosts. Across the five splits we use the exact sign test. Differences between two methods on MAWI also carry a paired bootstrap interval, with the same 2,000 resamples of held-out hosts applied to both methods.

\textit{Frozen anchor evaluation.} Choosing one anchor among several is a data-dependent selection, so we also freeze the anchor before any test label is read, in two designs. In the first, the training hosts are halved into a fitting half, on which the boosting model and the candidates are produced, and a selection half, on which the best candidate is chosen. In the second, the held-out hosts are halved into a validation half for selection and a test half for scoring. In both designs we score the most frequent (modal) anchor and the selected anchor, and test labels are used only for scoring.

\textit{Order control.} Each held-out trace is copied with its rows permuted, which keeps every second's values and destroys their order. Every query except the PSI-Miner playbook is scored again on the permuted copies. A query that uses order loses F1 on them, and a query on host aggregates does not change by construction. A small loss shows that these queries, over these predicates and at one-second resolution, do not use order.

\textit{Planted-order recovery.} In the synthetic control the ground truth is known. An executable query recovers the planted order when one of its rules, leaves or anchors contains, without negation, \pred{SYN\_DOM} at a lag that exceeds the lag of \pred{DPORT\_MANY} by a delay in the planted range, and the query beats the F1 of flagging every host by at least 0.05. For PSI-Miner the condition is that \pred{SYN\_DOM} appears in an earlier step of the antecedent than \pred{DPORT\_MANY}. A host-view method cannot recover order.

\textit{Planted-feature identification.} For SHAP we only check whether \pred{SYN\_DOM} and \pred{DPORT\_MANY} at lags in the planted relation are both among the three top-ranked features, because a ranking states no conjunction, polarity or decision relation.

\textit{Model score and query score.} The outputs differ in expressive capacity. A boosting model combines all lagged features, a RIPPER list is a disjunction of conjunctions, a tree is a set of leaf paths, and a mined rule or an anchor is one sequence or one conjunction. We separate two scores. The predictive score is the host F1 of the fitted model. The query score is the host F1 of an output that an analyst can execute without the model. For PSI-Miner, the tree, RIPPER and Anchors the two coincide. For gradient boosting only the predictive score exists. As a diagnostic we also execute the three top-ranked SHAP features as a conjunction in one second.

\textit{Event-level recall.} A host counts as found when any of its episodes is matched. In the synthetic control we also count episodes. An episode of an anomalous held-out host is matched when the query is positive in its B second, or, for PSI-Miner, when an antecedent completion places that second in the consequent window. Event-level recall is the share of matched episodes, reported per planted delay. The share of benign B seconds matched is the corresponding false-alarm count. Event recall alone rewards a query that fires on B seconds regardless of what preceded them, so we read the two counts together with planted-order recovery.

\textit{Explanation size.} Size is the number of literals for PSI-Miner and Anchors, the number of leaves for a tree, and the number of rules and conditions for RIPPER.

\textit{Compilation to SQL.}\label{sec:queries} A mined temporal rule compiles to SQL over a table \texttt{bins} with one row per host and second. A PSI-Miner antecedent $c_0 \,\#\#[l_1{:}h_1]\, c_1 \cdots \#\#[l_k{:}h_k]\, c_k$ becomes a self-join with one copy of the table per conjunction. Each predicate becomes a column comparison on its copy, and each delay becomes a constraint on the difference of the time columns of consecutive copies within one host (Fig.~\ref{lst:sql}). A lagged literal $P\_\mathrm{lag}k$ corresponds to the same construction with a fixed delay $k$. A second compiler translates the outputs of the tree, RIPPER and Anchors. A lagged literal becomes a left join of the copy at second $t-k$ of the same host, so that a missing second makes the predicate false, as in the zero padding of the bin view. A tree leaf or a RIPPER rule is a conjunction of such literals, and the query is the union of the conjunctions. A host-view rule becomes a condition on one row of aggregates per host, computed by a \texttt{GROUP BY} over the active seconds, and RIPPER's discretisation bins become range conditions.
We load the held-out traces into SQLite and check that each compiled query returns the same hosts as the model or rule it came from. This holds for all 21 PSI-Miner rules mined on four synthetic runs and for all 25 compiled tree, RIPPER and anchor queries on four synthetic runs and the first MAWI split.

The cost of a query grows with its number of steps, because each step adds one copy of the table to the join. We time three queries on the held-out hosts of the first MAWI split, 8,460,613 host-seconds of 13,725 hosts, in SQLite with an index on host and time. The delays are written as ranges on the time column of the later copy, which lets SQLite use the index, and this form returns the same hosts as the compiler output on three synthetic runs. The analyst query H2 (one copy, two literals) runs in 0.21\,s, the two-step rule of Fig.~\ref{lst:sql} in 0.37\,s and the four-literal rule of the delay sweep (four copies) in 1.21\,s, as medians of five runs. With the table on disk instead of in memory, the compiled tree, RIPPER and Anchors queries run in 1.1 to 3.4\,s on the same split.

\begin{figure}[t]
\footnotesize
\begin{verbatim}
-- SYN_DOM ##[1:2] DPORT_MANY
SELECT DISTINCT s0.host
FROM bins s0, bins s1
WHERE s0.syn_pct >= 50
  AND s1.ndport >= 10
  AND s1.host = s0.host
  AND s1.t - s0.t BETWEEN 1 AND 2;
\end{verbatim}
\caption{The antecedent of the rule mined on the synthetic control, compiled to SQL. The query returns the hosts to inspect.}
\label{lst:sql}
\end{figure}

\section{Results}
\label{sec:results}

\noindent The synthetic control answers RQ1 and RQ2, and the MAWI trace answers RQ3. Table~\ref{tab:experiments} summarises the experiments. In all tables, F1 is the host-level score on held-out hosts, and F1 perm.\ is the score on the same hosts with the event order of their traces destroyed.

\begin{table}[t]
\centering
\caption{Experiments, their data, what is varied, and the research question each one answers.}
\label{tab:experiments}
\scriptsize
\setlength{\tabcolsep}{2pt}
\begin{tabular}{@{}p{0.2\columnwidth}p{0.22\columnwidth}p{0.42\columnwidth}l@{}}
\toprule
\textbf{Experiment} & \textbf{Data} & \textbf{Varied or measured} & \textbf{RQ}\\
\midrule
Clean control & synthetic, 3 seeds & order recovery, permuted traces & RQ1\\
Stray events & synthetic, 3 seeds & stray A/B seconds at rate $n$ & RQ2\\
Variable delay & synthetic, 3 seeds & delay drawn from $[1,G]$; lag budget $L$ & RQ2\\
Episode counts & synthetic, 3 seeds & matched episodes per delay, 1 or 3 episodes per host & RQ2\\
Host-level hunt & MAWI, 5 splits & host F1, permuted traces, size & RQ3\\
Feature view & MAWI, 5 splits & predicate-only host features & RQ3\\
Second day & MAWI, 23 June 2024 & no retraining & RQ3\\
SQL timing & MAWI, split 0 & run time of compiled queries & all\\
\bottomrule
\end{tabular}
\end{table}

\subsection{RQ1: Recovery of a planted order}
\label{sec:rq1}

\noindent Every executable query that sees event order recovers the planted order, and no method on per-host aggregates does (Table~\ref{tab:rq1}). In the table, Order counts the seeds on which an executable query recovers the planted order, and Feat.\ counts the seeds on which the planted lagged features are among the SHAP top three. GBM rows score the boosting model, which is not a query. On the clean control, PSI-Miner, the tree, RIPPER and Anchors on the bin view reach F1 1.000 on all three seeds, with 438 of 438 anomalous and none of 483 benign held-out hosts returned over the seeds (Wilson lower bound 0.991 for recall and precision), and they name \pred{SYN\_DOM} two seconds before \pred{DPORT\_MANY}. Gradient boosting reaches the same F1 as a model, and SHAP ranks the two planted lagged features among its top three, which is planted-feature identification. Executed as a conjunction, the three SHAP features reach test F1 0.742 on the clean control, and 0.000 with the delay drawn from $[1,2]$, where they require \pred{SYN\_DOM} at lags 1 and 2 together. PSI-Miner mines \pred{SYN\_DOM} $\#\#[1{:}2]$ \pred{DPORT\_MANY} $\Rightarrow \Diamond_{[0,1]}$ \pred{ANOM}, and RIPPER learns the single rule \pred{SYN\_DOM\_lag2} $\wedge$ \pred{DPORT\_MANY\_lag0}. All these queries lose most of their F1 on the permuted test traces (0.217 to 0.311), so they use order. The host-view methods reach F1 0.163 to 0.468 with high variance across seeds and the same score on permuted traces, below the F1 of flagging every host (0.645), because the aggregates of both classes have the same distribution.

\begin{table}[t]
\centering
\caption{Clean synthetic control (gap 2\,s, no stray events). Host F1 on held-out hosts and on permuted test traces (mean $\pm$ s.d., three seeds), order recovery, SHAP feature identification and explanation size (seed 1). --: not applicable.}
\label{tab:rq1}
\scriptsize
\setlength{\tabcolsep}{1.2pt}
\begin{tabular}{@{}llccccl@{}}
\toprule
\textbf{Method} & \textbf{View} & \textbf{F1} & \textbf{F1 perm.} & \textbf{Order} & \textbf{Feat.} & \textbf{Size}\\
\midrule
PSI-Miner & temporal & 1.000 $\pm$ 0.000 & 0.311 $\pm$ 0.033 & 3/3 & -- & 2 literals\\
Tree d3 & bin & 1.000 $\pm$ 0.000 & 0.217 $\pm$ 0.053 & 3/3 & -- & 3 leaves\\
RIPPER & bin & 1.000 $\pm$ 0.000 & 0.217 $\pm$ 0.053 & 3/3 & -- & 1 rule, 2 cond.\\
GBM (model) & bin & 1.000 $\pm$ 0.000 & 0.217 $\pm$ 0.053 & -- & 3/3 & SHAP 3 of 52\\
Anchors & bin & 1.000 $\pm$ 0.000 & 0.217 $\pm$ 0.053 & 3/3 & -- & 2 literals\\
Tree d3 & host & 0.441 $\pm$ 0.283 & 0.441 $\pm$ 0.283 & 0/3 & -- & 8 leaves\\
RIPPER & host & 0.163 $\pm$ 0.172 & 0.163 $\pm$ 0.172 & 0/3 & -- & 1 rule, 2 cond.\\
GBM (model) & host & 0.468 $\pm$ 0.050 & 0.468 $\pm$ 0.050 & -- & 0/3 & SHAP 3 of 21\\
\bottomrule
\end{tabular}
\end{table}

\subsection{RQ2: Stray events and variable delay}
\label{sec:rq2}

\noindent Under a variable delay, the temporal miner keeps its accuracy with one four-literal rule but misses every delay above six seconds. The two-step pair rule keeps host F1 of at least 0.991 with two literals, and RIPPER with an eight-second lag budget matches every episode with up to 23 conditions. Under stray events the rule learners on lagged predicates and the pair rules do best (Table~\ref{tab:rq2}). In all perturbed configurations PSI-Miner uses bias $+1$ and the rule selected on training hosts, and gradient boosting is scored as a model.

\begin{figure}[t]
\centering
\begin{tikzpicture}
\definecolor{c1}{HTML}{2A78D6}\definecolor{c2}{HTML}{EB6834}\definecolor{c3}{HTML}{1BAF7A}\definecolor{c4}{HTML}{B07800}
\begin{groupplot}[group style={group size=1 by 2, vertical sep=6pt, x descriptions at=edge bottom},
  scale only axis, width=0.83\columnwidth, xmin=1.6, xmax=8.4, xtick={2,4,6,8},
  tick label style={font=\scriptsize}, label style={font=\footnotesize},
  every axis plot/.append style={line width=1pt, mark size=1.8pt},
  ymajorgrids, grid style={black!12}, axis line style={black!60},
  xlabel={Upper bound $G$ of the delay range $[1,G]$ (s)}]
\nextgroupplot[height=2.9cm, ymin=0.45, ymax=1.04, ylabel={Host F1},
  legend style={font=\scriptsize, draw=none, at={(0.5,1.03)}, anchor=south,
    legend columns=2, /tikz/every even column/.append style={column sep=5pt}}]
\addplot[color=c1, mark=*, solid] coordinates {(2,1.000) (4,1.000) (6,1.000) (8,0.993)};
\addlegendentry{PSI-Miner}
\addplot[color=c2, mark=square*, dashed] coordinates {(2,1.000) (4,1.000) (6,1.000) (8,1.000)};
\addlegendentry{RIPPER, $L{=}8$}
\addplot[color=c3, mark=triangle*, dotted] coordinates {(2,1.000) (4,0.645) (6,0.645) (8,0.645)};
\addlegendentry{RIPPER, $L{=}3$}
\addplot[color=c4, mark=diamond*, dashdotted] coordinates {(2,0.941) (4,0.770) (6,0.546) (8,0.636)};
\addlegendentry{Anchors, $L{=}3$}
\addplot[black!55, line width=0.6pt, densely dashed, mark=none, forget plot] coordinates {(1.6,0.645) (8.4,0.645)};
\node[font=\scriptsize, text=black!65, anchor=north west] at (axis cs:1.65,0.59) {flags every host (0.645)};
\nextgroupplot[height=2.2cm, ymode=log, ymin=1.5, ymax=60, ytick={2,5,10,20,50},
  yticklabels={2,5,10,20,50}, ylabel={Size}, log basis y=10]
\addplot[color=c1, mark=*, solid] coordinates {(2,3) (4,4) (6,4) (8,4)};
\addplot[color=c2, mark=square*, dashed] coordinates {(2,4) (4,8) (6,16) (8,23)};
\addplot[color=c3, mark=triangle*, dotted] coordinates {(2,4) (4,11) (6,35) (8,24)};
\addplot[color=c4, mark=diamond*, dashdotted] coordinates {(2,2) (4,2) (6,2) (8,3)};
\end{groupplot}
\end{tikzpicture}
\caption{Delay sweep. Mean host F1 over three seeds (top) and explanation size on seed 1 (bottom, log scale; literals for PSI-Miner and Anchors, conditions for RIPPER). The grey dashed line is the F1 of flagging every host. Host F1 hides missed long delays, which Table~\ref{tab:event} counts per episode.}
\label{fig:delay}
\end{figure}
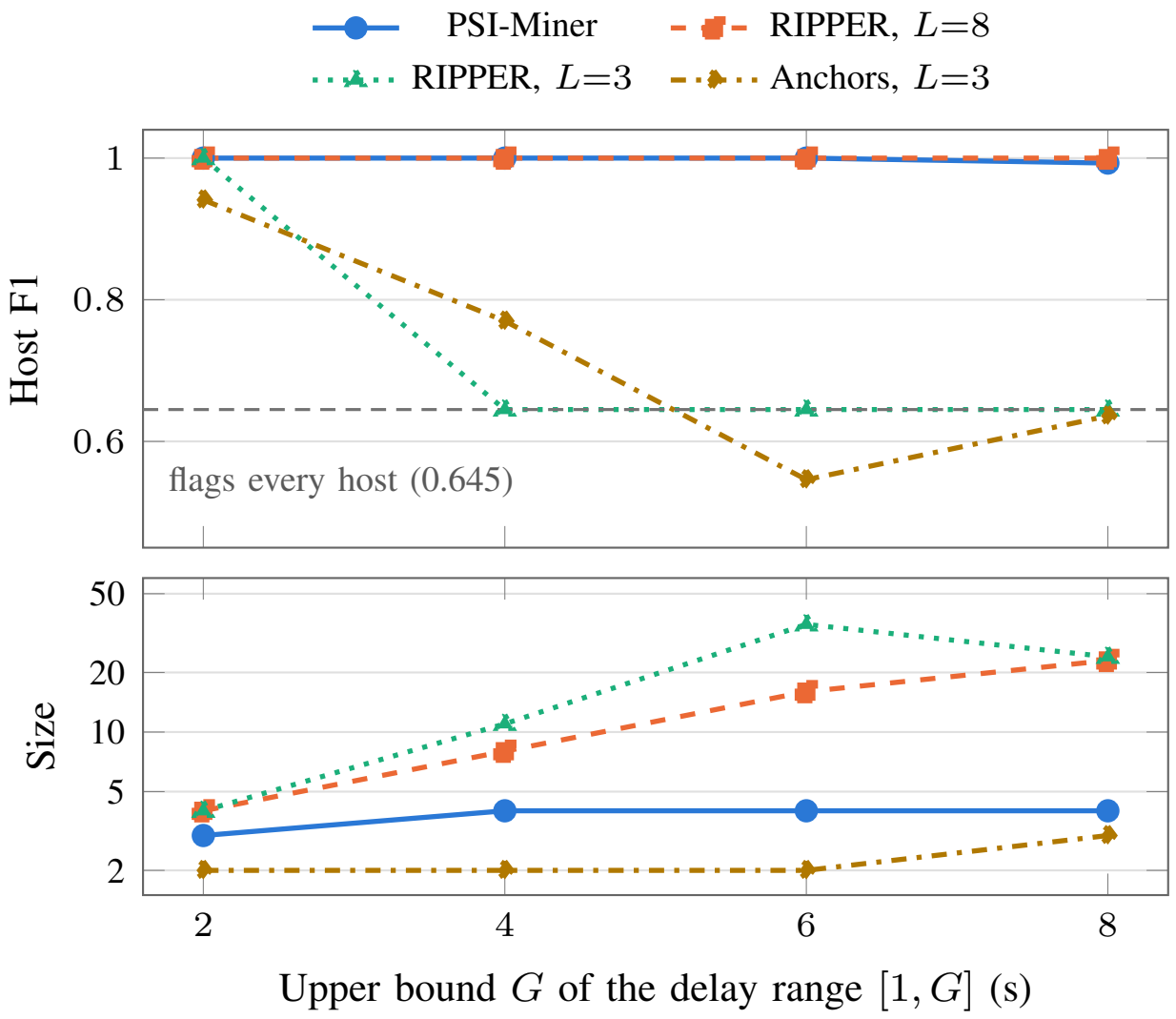

\textit{Variable delay.} With the delay drawn from $[1,G]$ (Fig.~\ref{fig:delay}), PSI-Miner at bias $+1$ with the rule selected on the training hosts reaches F1 1.000 for $G=2,4,6$ and 0.993 for $G=8$, recovers the planted order on every seed, and needs at most four literals. For $G \ge 4$ it returns the same rule on every seed, \pred{SYN\_DOM} $\#\#[0{:}3]$ $\neg$\pred{SYN\_DOM} $\#\#[0{:}2]$ $\neg$\pred{SYN\_DOM} $\#\#[0{:}1]$ \pred{DPORT\_MANY}. This rule covers delays of up to six seconds, the longest that four steps allow at one-second resolution. At $G=8$ it still finds almost every anomalous host, because each host has three episodes and a host is missed only when all three delays exceed six seconds, which has probability $(2/8)^3 = 1.6\%$ under uniform delays. Host F1 does not show whether the long delays are covered, so Table~\ref{tab:event} counts episodes instead.

\textit{Event-level recall.} At $G=8$ the rule matches every episode with a delay of at most six seconds and none of the 318 episodes with a delay of seven or eight seconds, an event-level recall of 0.758 (996 of 1,314 episodes over three seeds, 95\% interval 0.734 to 0.780). The Wilson upper bound for the long delays is 0.012. In a control with one episode per host and otherwise identical traces, the miner selects the same rule on every seed. Its host F1 at $G=8$ falls to 0.875 $\pm$ 0.013, with host and event recall 0.779 (341 of 438), and again 0 of 97 episodes at seven or eight seconds. For $G \le 6$ it keeps F1 1.000 with one episode per host. RIPPER and gradient boosting with $L=8$ match every episode in both settings and no benign B second with three episodes per host. With $L=3$ the tree and RIPPER reach event recall 1.000 and 0.995 only by matching 966 and 954 of the 1,449 benign B seconds, so their event precision is 0.576 and 0.578, against 1.000 for the mined rule and for the $L=8$ learners.

\textit{Lag-based learners.} With $L=3$ the lag-based learners cannot see delays above three seconds. For $G \ge 4$ RIPPER then returns a rule list that flags every host (F1 0.645, the score of flagging all hosts at the base rate of 0.476), and the tree does so for $G \ge 6$. With $L=8$, RIPPER reaches F1 1.000 for every $G$, with a list that grows from 4 rules and 8 conditions ($G=4$) to 9 rules and 23 conditions ($G=8$). Gradient boosting with $L=8$ also reaches 1.000 as a model, and its readable output is a list of three lagged features. The temporal miner needs no lag budget, but its four-step sequence bounds the delay it can cover.

\textit{Anchors under variable delay.} With $L=3$ the modal anchor reaches F1 0.546 to 0.770 and does not recover the planted order for $G \ge 6$, because one local anchor covers one delay value. In both frozen designs the modal and the selected anchors stay between F1 0.546 and 0.770 for $G=4,6,8$, and neither recovers the planted order for $G \ge 6$.

\begin{table}[t]
\centering
\caption{Delay drawn from $[1,8]$. Host F1 (mean over three seeds), event-level recall, episodes matched at delays of 7 or 8\,s, benign B seconds matched, and event precision P, the share of matched B seconds that belong to an anomalous episode (pooled over seeds).}
\label{tab:event}
\scriptsize
\setlength{\tabcolsep}{3pt}
\begin{tabular}{@{}lccccc@{}}
\toprule
\textbf{Method} & \textbf{Host F1} & \textbf{Event recall} & \textbf{Delay 7--8\,s} & \textbf{Benign B} & \textbf{Event P}\\
\midrule
\multicolumn{6}{@{}l}{\emph{Three episodes per host}}\\
PSI-Miner & 0.993 & 0.758 & 0/318 & 0/1449 & 1.000\\
Tree d3, $L{=}3$ & 0.645 & 1.000 & 318/318 & 966/1449 & 0.576\\
RIPPER, $L{=}3$ & 0.645 & 0.995 & 317/318 & 954/1449 & 0.578\\
RIPPER, $L{=}8$ & 1.000 & 1.000 & 318/318 & 0/1449 & 1.000\\
GBM, $L{=}3$ & 0.697 & 0.728 & 188/318 & 518/1449 & 0.649\\
GBM, $L{=}8$ & 1.000 & 1.000 & 318/318 & 0/1449 & 1.000\\
Anchors, $L{=}3$ & 0.636 & 0.327 & 90/318 & 234/1449 & 0.648\\
\midrule
\multicolumn{6}{@{}l}{\emph{One episode per host}}\\
PSI-Miner & 0.875 & 0.779 & 0/97 & 0/483 & 1.000\\
Tree d3, $L{=}3$ & 0.736 & 1.000 & 97/97 & 315/483 & 0.582\\
RIPPER, $L{=}3$ & 0.732 & 0.991 & 97/97 & 313/483 & 0.581\\
RIPPER, $L{=}8$ & 0.982 & 1.000 & 97/97 & 17/483 & 0.963\\
GBM, $L{=}3$ & 0.654 & 0.674 & 46/97 & 161/483 & 0.647\\
GBM, $L{=}8$ & 1.000 & 1.000 & 97/97 & 0/483 & 1.000\\
Anchors, $L{=}3$ & 0.366 & 0.352 & 29/97 & 179/483 & 0.463\\
\bottomrule
\end{tabular}
\end{table}

\textit{Stray events.} With stray A and B seconds at rate $n$, the bin-view tree, RIPPER, gradient boosting and Anchors keep the planted order on every seed and degrade smoothly, from F1 0.982 at $n=0.01$ to 0.848--0.849 at $n=0.1$, with two rules and five or six conditions for RIPPER. No single PSI-Miner query recovers the planted order at any $n \ge 0.01$. At bias 0 it explains only the negated target, and at bias $+1$ the best rule by either selection flags every host (F1 0.645).
In both frozen designs, the modal and the selected anchors reach F1 0.977 to 0.982 at $n=0.01$ and 0.848 to 0.854 at $n=0.1$, and recover the planted order on every seed.

\textit{Rule selection.} At bias $+1$ PSI-Miner's own correlation score ranks rules that fire on every host first. Selecting by that score gives F1 0.645 (row ``own score'' in Table~\ref{tab:rq2}) in every perturbed configuration, and selecting by host F1 on the training hosts gives the values above. The miner's bin-level score does not measure host-level outcomes, so a temporal miner used for hunting needs a separate selection step on training hosts.

\textit{Exhaustive pair rules.} The pair search recovers the planted order on all 39 synthetic runs, the clean control, the stray-event and delay sweeps and the one-episode control, with one rule of two literals. On the clean control it selects \pred{SYN\_DOM} $\#\#[2{:}2]$ \pred{DPORT\_MANY} with F1 1.000 on every seed. Under stray events it keeps F1 0.982, 0.912 and 0.848 at $n=0.01$, 0.05 and 0.1, the scores of the lag-based learners. With the delay drawn from $[1,8]$ it reaches F1 0.999 with a window of seven seconds, where RIPPER needs 23 conditions. The same rule with the two events reversed scores at most 0.336 F1 on any synthetic run.

\begin{table}[t]
\centering
\caption{Host F1 under stray events at rate $n$ (gap 2\,s) and under a delay drawn from $[1,G]$, mean over three seeds. --: not run.}
\label{tab:rq2}
\footnotesize
\setlength{\tabcolsep}{2.2pt}
\begin{tabular}{@{}lcccccc@{}}
\toprule
\multirow{2}{*}{\textbf{Method}} & \multicolumn{3}{c}{\textbf{Stray events $n$}} & \multicolumn{3}{c}{\textbf{Delay $[1,G]$}}\\
\cmidrule(lr){2-4}\cmidrule(l){5-7}
 & \textbf{0.01} & \textbf{0.05} & \textbf{0.1} & $\boldsymbol{G{=}4}$ & $\boldsymbol{G{=}6}$ & $\boldsymbol{G{=}8}$\\
\midrule
PSI-Miner & 0.645 & 0.645 & 0.645 & 1.000 & 1.000 & 0.993\\
PSI-Miner, own score & 0.645 & 0.645 & 0.645 & 0.645 & 0.645 & 0.645\\
Pair rules & 0.982 & 0.912 & 0.848 & 1.000 & 0.991 & 0.999\\
RIPPER, $L{=}3$ & 0.982 & 0.912 & 0.849 & 0.645 & 0.645 & 0.645\\
RIPPER, $L{=}8$ & -- & -- & -- & 1.000 & 1.000 & 1.000\\
Tree d3, $L{=}3$ & 0.982 & 0.912 & 0.848 & 0.945 & 0.645 & 0.645\\
GBM, $L{=}3$ & 0.982 & 0.912 & 0.849 & 0.994 & 0.879 & 0.697\\
GBM, $L{=}8$ & -- & -- & -- & 1.000 & 1.000 & 1.000\\
Anchors, $L{=}3$ & 0.982 & 0.912 & 0.848 & 0.770 & 0.546 & 0.636\\
Tree d3, host & 0.535 & 0.610 & 0.599 & 0.465 & 0.528 & 0.424\\
\midrule
RIPPER $L{=}8$ size & & & & 8 cond. & 16 cond. & 23 cond.\\
PSI-Miner size & & & & 4 lit. & 4 lit. & 4 lit.\\
Pair rule size & 2 lit. & 2 lit. & 2 lit. & 2 lit. & 2 lit. & 2 lit.\\
\bottomrule
\end{tabular}
\end{table}

\subsection{RQ3: Labelled backbone traffic}
\label{sec:rq3}

\noindent On the MAWI trace the separating signal lies in per-host aggregates, and none of the evaluated queries gains materially from event order (Table~\ref{tab:rq3}). PSI-Miner's rules do not exceed the score of flagging every host, and the exhaustive pair rules use only the proximity of two events in time. Most hosts labelled anomalous are servers that answer flagged clients, so the labels mark the shape of replies and name no attacker step.

\textit{Host aggregates.} Over five splits, each with 13,712 to 13,974 held-out hosts and a base rate between 0.249 and 0.256, gradient boosting on host aggregates reaches F1 0.697 $\pm$ 0.014 as a model. The best executable queries are the depth-3 tree (0.580 $\pm$ 0.041) and RIPPER (0.576 $\pm$ 0.041) on the same aggregates. Gradient boosting on host aggregates has the highest F1 on each of the five splits, and on each split its 95\% bootstrap interval is disjoint from the interval of every other method. The five splits partition the hosts of one trace and are not independent environments. The exact two-sided sign test over them gives $p = 0.0625$, the smallest value that five splits allow, so the result is a consistent lead on the evaluated partitions of one trace. A paired bootstrap over the same held-out hosts puts the lead of host-view boosting over the host-view tree at 0.065 to 0.159 F1 and over host-view RIPPER at 0.084 to 0.156, with the lower 95\% bound above zero on every split.

\textit{View and feature representation.} The lead of the host view over the bin view mixes the learning target, the continuous means and maxima, and the absence of lags. A host view built only from the predicates, the number of active seconds and the fraction of active seconds in which each predicate of Table~\ref{tab:preds} holds, reaches F1 0.616 $\pm$ 0.016 with boosting, 0.537 $\pm$ 0.020 with the tree and 0.475 $\pm$ 0.037 with RIPPER. Aggregating the same predicates per host and learning the host class accounts for most of the gap between bin-view boosting (0.469) and host-view boosting (0.697), and the continuous features add 0.075 to 0.086 F1 on each split (paired 95\% intervals above zero). Part of the host-view advantage therefore comes from the feature representation.

\textit{Precision at realistic prevalence.} The held-out sets contain three benign hosts per anomalous host by construction (Section~\ref{sec:mawi}). Precision at this base rate of about 0.25 is not the hit rate of a hunt over all hosts of the link. Host-view boosting flags 0.197 $\pm$ 0.018 of the benign held-out hosts. With its recall and this false-positive rate, a prevalence of 5\% would give precision 0.186, about five hosts inspected per anomalous host found, and a prevalence of 1\% precision 0.042, about 24 hosts. For the host-view tree the false-positive rate is 0.269 and the precision at 1\% is 0.029.

\textit{Order on MAWI.} The bin-view methods stay close to the score of flagging every host. Their queries reduce to ``the host is active'' with one or more further conditions, such as \pred{ACTIVE\_lag0} $\wedge$ \pred{UDP\_DOM\_lag0} for RIPPER on the first split (precision 0.281, recall 0.997). Apart from the pair rules described below, no query on any split loses more than 0.015 F1 on the permuted test traces. The largest losses are 0.015 for the modal anchor and 0.008 for bin-view gradient boosting, both on split 1. Only the anchor loss exceeds the half-width of its bootstrap interval (0.014), and for none of the 35 method-split pairs are the intervals of the original and the permuted score disjoint. At this resolution and over this vocabulary, the queries are insensitive to order. Whether other predicates or a finer resolution would expose order in these labels is not tested.

\textit{PSI-Miner and pair rules.} With bias 0, PSI-Miner mines a target rule on splits 0, 1 and 3, and none of the three returns an anomalous held-out host. With bias $+1$ it mines target rules on splits 0 to 3. The rules selected on the training hosts reach F1 0.205 on split 0 and 0.196 on split 2, with precision 0.196 and 0.185, below the base rate, and F1 0 on splits 1 and 3. On the permuted traces their F1 changes by at most 0.002. This result concerns labels whose signal lies in aggregates and does not test the miner on ordered attack steps.

The exhaustive pair search gives a temporal rule on every split. It selects \pred{SMALL\_DOM} $\#\#[1{:}8]$ \pred{PKTS\_HI} on four splits and the reverse pair with a window of $[1,7]$ on split 0, and reaches F1 0.456 $\pm$ 0.003 with precision 0.496, against about 0.40 for flagging every host. It is the only query whose F1 falls on the permuted traces by more than its interval, by 0.053 to 0.079. The same rule with its two events reversed reaches 0.464, so the rule detects hosts with small packets and a high packet rate within a few seconds of each other, in either order.

\begin{table}[t]
\centering
\caption{Host-level hunt queries on MAWI (19 November 2024), mean $\pm$ s.d.\ over five splits. F1 perm.: F1 on row-permuted test traces. Size on split 0; SHAP 3/21: top three of 21 host features; r.: rules; c.: conditions; $^{*}$split 0 only; $^{\dagger}$bias $+1$.}
\label{tab:rq3}
\scriptsize
\setlength{\tabcolsep}{1.2pt}
\begin{tabular}{@{}llcccl@{}}
\toprule
\textbf{Method} & \textbf{View} & \textbf{P} & \textbf{F1} & \textbf{F1 perm.} & \textbf{Size}\\
\midrule
\multicolumn{6}{@{}l}{\emph{Predictive models}}\\
GBM (model) & host & 0.592 $\pm$ 0.021 & 0.697 $\pm$ 0.014 & 0.697 $\pm$ 0.014 & SHAP 3/21\\
GBM (model) & bin & 0.310 $\pm$ 0.010 & 0.469 $\pm$ 0.014 & 0.465 $\pm$ 0.012 & SHAP 3/52\\
\midrule
\multicolumn{6}{@{}l}{\emph{Executable queries}}\\
Tree d3 & host & 0.495 $\pm$ 0.066 & 0.580 $\pm$ 0.041 & 0.580 $\pm$ 0.041 & 5 leaves\\
RIPPER & host & 0.564 $\pm$ 0.091 & 0.576 $\pm$ 0.041 & 0.576 $\pm$ 0.041 & 11 r., 21 c.\\
RIPPER & bin & 0.278 $\pm$ 0.004 & 0.434 $\pm$ 0.005 & 0.434 $\pm$ 0.005 & 2 r., 5 c.\\
Anchors & bin & 0.306 $\pm$ 0.070 & 0.407 $\pm$ 0.099 & 0.403 $\pm$ 0.104 & 3 literals\\
Tree d3 & bin & 0.242 $\pm$ 0.054 & 0.342 $\pm$ 0.131 & 0.342 $\pm$ 0.131 & 5 leaves\\
Analyst H1--H6 & bin & 0.220 $\pm$ 0.003 & 0.155$^{*}$ & -- & 6 queries\\
Pair rules & temporal & 0.496 $\pm$ 0.014 & 0.456 $\pm$ 0.003 & 0.392 $\pm$ 0.008 & 2 literals\\
PSI-Miner$^{\dagger}$ & temporal & \multicolumn{3}{c}{rules on 4 splits, F1 $\le$ 0.205} & 3--4 lit.\\
\bottomrule
\end{tabular}
\end{table}

\textit{Anchors.} In both frozen designs, Anchors do not exceed the bin-view boosting model (F1 0.468 to 0.469). The modal anchor reaches F1 0.333 to 0.407 and returns every test host on splits 0 and 2, and the selected anchor reaches 0.463 to 0.468. Executed as a conjunction, the three SHAP features of the bin-view model reach F1 0.008 $\pm$ 0.003.

\textit{Label semantics.} On split 0, SHAP ranks the mean share of small packets, the mean bytes per packet and the mean SYN share highest, and the tree splits on the SYN share, the small-packet share and the mean SYN-ACK count. These features describe the traffic shape of a host and contain no event order. The labels account for this shape. Of the 6,934 anomalous hosts, 6,863 carry the point-to-point or point-to-multipoint classes (mptp, mptmp). Of the 29 anomalous MAWILab rules in those classes, 19 name no source address, and 12 of these fix a source port (443 in eight cases, and 22, 1433, 6379, 10443) and one destination address. Such a rule marks every server that answers that client from that port as an anomalous source. Most anomalous hosts are responders, whose distinguishing property is the shape of their replies. This label construction favours aggregate features. Redundant episodes, broad predicates and host-level aggregation can also keep a score unchanged when event order changes.

\textit{Analyst playbook and a second day.} The analyst playbook has precision 0.220 $\pm$ 0.003 and recall 0.119 $\pm$ 0.001 over the five splits. The aggregate result degrades on a second day. Trained on 19 November and scored on 23 June 2024 without retraining, the tree falls to F1 0.434 (precision 0.496, recall 0.386), and the analyst playbook falls to F1 0.124.

\section{Discussion}
\label{sec:discussion}

\noindent\textit{Deploying the queries.} The queries need one table with one row per host and second. A security operations centre (SOC) that runs Zeek already logs every connection with its originator, responder, port, state and timestamps~\cite{paxson1999bro}, and most columns of Table~\ref{tab:preds} are aggregates of those fields per originator and second. The per-second table is close to a view over existing connection logs, and the compiled queries could run in the query language of a security information and event management (SIEM) system, such as the AI-augmented SIEM platforms of recent practitioner studies~\cite{koutidis2026crasiem,koutidis2026nemo,kekatos2026cyberbridge}. We have not tested this on Zeek logs. Thresholds stay visible in the query, so an analyst who finds a rule too broad for the local network can raise a threshold and rerun it.

\textit{Labels as ground truth.} MAWILab labels come from an ensemble of unsupervised detectors~\cite{fontugne2010mawilab}. A query that matches them reproduces the ensemble's view, which may include errors of the detectors. The MAWI evaluation measures agreement with MAWILab. Agreement with confirmed attacks is not measured. The labels mark anomalous traffic, much of it from responders, and name neither the attacking host nor the order of its steps. The MAWI study therefore shows which methods reproduce the output of these detectors and whether their queries depend on order. Labelled multi-stage attack data, in which the order of steps is known, would test the temporal methods where they should help most.

\textit{Scope of the comparison.} Each entry is a configuration of method, view and target, so the comparison ranks configurations and does not isolate algorithms. The predicate-only host view shows that the feature representation explains part of the host-view lead on MAWI. The comparison covers methods whose output can be read and run as a query. Recurrent, attention-based and graph-based sequence models could give an upper bound on predictive score. On the synthetic control, gradient boosting with an eight-second lag budget already reaches F1 1.000. On MAWI, an opaque sequence model as an upper bound is left to future work.

\textit{Threats to validity.} The synthetic control plants one two-event order with fixed event shapes, and real attacks have more steps and less regular timing. Its target is marked on the B second, so the bin-view learners and the miner receive per-second supervision that a hunt on host labels alone would not have. Each synthetic configuration has three seeds that share one split of the host names. Three seeds are too few for a test across seeds, so the synthetic results carry means, standard deviations and Wilson intervals on pooled counts, and small differences between methods there are not established. The MAWI bootstrap intervals resample hosts within one trace and do not cover variation between days or links. The compared outputs differ in expressive capacity, and the predictive score of a boosting model is not comparable to the score of a single readable query. The MAWI study uses one link and two 15-minute traces, and its labels mark anomalous hosts without attack stages. The five splits partition one trace and are not independent environments, and the drop on the second day shows that the scores do not transfer between days without retraining. The predicate thresholds are fixed by hand. Hosts are grouped by anonymised source address, so a source behind address translation appears as one host and a scanner that rotates addresses appears as many. The one-second resolution hides structure at shorter time scales~\cite{jung2004trw}.

\textit{Data and ethics.} The MAWI traces are public, carry no payload and have anonymised addresses. The MAWILab labels are public. No traffic was collected for this study. The released host lists contain only hashes of the anonymised addresses.

\section{Conclusion}
\label{sec:conclusion}

\noindent In this paper, we studied temporal rule mining, rule learners, a shallow tree and two post-hoc explanation methods as sources of threat-hunting queries, under one protocol. We showed that every executable query that sees event order recovers a planted two-event order (F1 1.000 on three seeds), and that methods on per-host aggregates do not. SHAP identified the planted features without stating a rule.

We also showed that host-level scores can hide missed events. With delays of one to eight seconds, the temporal miner kept host F1 0.993 with one four-literal rule, but the rule covers delays of at most six seconds and matched 996 of the 1,314 episodes. In contrast, RIPPER and gradient boosting with an eight-second lag budget matched every episode, with up to 23 conditions for RIPPER. Under stray events the lag-based learners kept F1 0.848 to 0.982, and the miner's best query recovered nothing. The miner needs rule selection on training hosts, because its own score prefers rules that fire everywhere.

On a labelled backbone trace, the best model used host aggregates (F1 0.697), and the best executable query was a depth-3 tree on the same aggregates (F1 0.580). Host-level fractions of the predicates alone gave boosting F1 0.616, and most hosts labelled anomalous were servers answering flagged clients. PSI-Miner's rules reached at most F1 0.205, below the score of flagging every host. The exhaustive two-step search reached F1 0.456 and kept its score with the two events reversed, so on these labels the temporal rules capture the proximity of events in time.

For an analyst, the mined and lagged rules are short enough to read in full, and a four-literal rule runs over 8.5 million host-seconds in 1.2\,s. Rules and anchors should be selected on training hosts only, and temporal coverage should be measured per episode as well as per host. Future work will test whether a temporal miner and a lag-based learner are complementary on labelled multi-stage attack sequences, and will add an opaque sequence model as an upper bound on real traffic.

\section*{Acknowledgment}
This work has received funding from the European Union's Digital Europe Programme under grant agreement No~101249702 (CYBER-BRIDGE). The authors used Anthropic's Claude to assist with the editing of the manuscript and the automation of the experiments.

\bibliographystyle{IEEEtran}
\bibliography{refs}
\end{document}